\documentclass[11pt]{article}
\usepackage[margin=1in]{geometry}
\usepackage{graphicx}
\usepackage{amsmath,amssymb,amsthm,booktabs,microtype}
\usepackage[hidelinks]{hyperref}
\newtheorem{theorem}{Theorem}

\newtheorem{lemma}{Lemma}
\newcommand{\id}{\mathbb I}
\newcommand{\norm}[1]{\left\lVert#1\right\rVert}
\newcommand{\AME}{\mathrm{AME}}
\newcommand{\Tr}{\operatorname{Tr}}
\title{Absolutely maximally entangled states of fifteen qutrits do not exist}
\hypersetup{pdfauthor={Palash Pandya}}
\author{Palash Pandya\\[4pt]
  \small Center for Quantum-Enabled Computing, Center for Theoretical Physics,\\
  \small Polish Academy of Sciences\\
  \small Aleja Lotnik\'{o}w 32/46, 02-668 Warsaw, Poland}
\date{}
\begin{document}
\maketitle

\begin{abstract}
No pure state of fifteen qutrits can have every seven-qutrit reduction maximally mixed. The prescribed marginal purities satisfy the shadow inequalities and Scott's correlation tests on two copies. On three copies, we obtain two families of inequalities, one using three identical copies and the other using two copies and a complex conjugate. A positive combination of these inequalities cancels the undetermined expectation values and gives an exact contradiction. We also exclude equality in Scott's bounds, with six qubits as the sole exception.
\end{abstract}

\section{Introduction}

A pure state of $n$ parties, each with local dimension $d$, is absolutely maximally entangled, written $\AME(n,d)$, if every reduced state on at most $\lfloor n/2\rfloor$ parties is maximally mixed. Such states define pure quantum codes~\cite{Scott,RainsSingleton} and perfect tensors~\cite{Pastawski} and can be used for quantum secret sharing~\cite{HelwigAME}.

For qutrits, examples are known for $2\le n\le7$ and for $n=9,10$~\cite{DanielsenGraph,Danielsen,HuberTable}. Evaluating the shadow inequalities excludes $n=8$, $12\le n\le14$, and $16\le n\le23$~\cite{Rains,HuberShadow,Supplement}. Scott's bounds exclude all $n>23$~\cite{Scott}. These tests leave eleven and fifteen qutrits. Danielsen showed that no stabilizer AME state exists for eleven qutrits, and Sanchez showed the same for fifteen~\cite{Danielsen,Sanchez}.

\begin{theorem}\label{thm:main}
No pure state of fifteen qutrits has all its seven-party reduced states maximally mixed. In particular $\AME(15,3)$ does not exist.
\end{theorem}

Any density matrix with these marginals must have rank at least two. The theorem also excludes pure qutrit codes of length fifteen and distance eight, since each unit codeword of a pure distance-eight code has maximally mixed reductions on seven parties~\cite{Scott,HuberGrassl}.

Mergen~\cite{Mergen} studies permutation invariants on three copies, including positivity tests with one copy transposed. We combine ordinary and transposed tests to bound the same linear combination of unknown expectations from opposite sides.

Section~\ref{sec:twocopy} shows why the prescribed purities satisfy the two-copy inequalities. In Section~\ref{sec:three} we trace out one of three copies to determine $377$ of the $448$ permutation expectations. A positive combination of ordinary and transposed tests eliminates the remaining $71$. We use the same permutations to prove Theorem~\ref{thm:scott}, which rules out equality in Scott's bounds in every local dimension except for the case of six qubits.

\paragraph{Note added.}
During the preparation of this manuscript, we became aware of a concurrent proof of Theorem~\ref{thm:main} by MathWorkbench / felayerlatos~\cite{MathWorkbench}. The two proofs use different representations of the positivity tests but yield equivalent certificates under the AME assumptions and the same exact contradiction, $-775\,168/729<0$.

\section{Two copies}
\label{sec:twocopy}

\subsection{Marginal purities}
Let $\rho=|\psi\rangle\langle\psi|$ and let $\rho_S$ denote the reduced state on a set $S$ of parties. If $\psi$ is AME, then $\rho_S=\id/d^{|S|}$ for $|S|\le\lfloor n/2\rfloor$. The Schmidt decomposition gives $\rho_S$ and $\rho_{S^c}$ the same nonzero spectrum, so
\begin{equation}
 \Tr(\rho_S^2)=d^{-\min(|S|,\,n-|S|)}\quad\text{for every }S.
 \label{eq:purity}
\end{equation}
These purities determine the expectation of every product of local swaps on two copies. If $F_i$ exchanges the two copies of party $i$, then $\langle\psi|^{\otimes2}\prod_{i\in S}F_i|\psi\rangle^{\otimes2}=\Tr(\rho_S^2)$.

\subsection{The two families of two-copy tests}
\paragraph{Shadow inequalities.}
The local operators $(\id\pm F_i)/2$ project onto the symmetric and antisymmetric subspaces of the two copies of party $i$. Their products over all parties form a projective measurement on $\psi\otimes\psi$. The probability of the antisymmetric outcome exactly on a set $T$ is
\begin{equation}
 p(T)=2^{-n}\sum_{S}(-1)^{|S\cap T|}\Tr(\rho_S^2)\ \ge 0 .
 \label{eq:shadow}
\end{equation}
These probabilities give the shadow inequalities~\cite{Rains,HuberShadow}.

\paragraph{Scott's bound.}
Transpose the second copy. The swap becomes $F_i^{T_2}=d\,\Phi_i$, where $\Phi_i$ projects onto the maximally entangled vector $d^{-1/2}\sum_a|aa\rangle$. The vector $|\psi\rangle\otimes|\bar\psi\rangle$ is the vectorization of $\rho$, and $\Phi_i$ selects the component of $\rho$ that acts as the identity on party $i$. At each party perform the measurement with projectors $\Phi_i$ and $\id-\Phi_i$. The probability of obtaining $\id-\Phi_i$ exactly on the set $S$ is
\begin{equation}
 d^{-n}\,a(S)\ \ge 0,
 \label{eq:scottweight}
\end{equation}
where $a(S)$ is the correlation weight supported exactly on $S$. In an orthogonal local operator basis containing the identity and normalized by $\Tr(E^\dagger E)=d$, it is the sum of $|\Tr(E^\dagger\rho)|^2$ over basis products supported exactly on $S$. Orthogonality gives $d^{|S|}\Tr(\rho_S^2)=\sum_{U\subseteq S}a(U)$, so the purities fix every $a(S)$. For $n\ge4$, requiring $a(S)\ge0$ at $|S|=\lfloor n/2\rfloor+2$ gives Scott's bound~\cite{Scott}
\begin{equation}
 n\le 2d(d+1)-1\ \ (n\text{ odd}),\qquad n\le 2(d^2-1)\ \ (n\text{ even}).
 \label{eq:scottbound}
\end{equation}

\subsection{The prescribed fifteen-qutrit purities}
For $n=15$ and $d=3$, $p(T)$ depends only on $|T|$. It vanishes for odd $|T|$ because complementary sets have equal purities and opposite signs in Eq.~\eqref{eq:shadow}. For even $|T|$ the smallest numerator $2^{15}3^7p(T)$ is $48$. The weights $a(S)$ vanish on nonempty sets of size at most seven and are positive on larger sets. Thus the prescribed purities satisfy both families of inequalities~\cite{Supplement}.

\section{Three copies}
\label{sec:three}

\subsection{Three-copy invariants}
On three copies, each party carries one of the six permutations of the copies,
\[
 e,\quad r=(123),\quad r^2,\quad s=(12),\quad rs,\quad r^2s .
\]
A choice of one permutation per party defines an operator $W$ on $(\mathbb C^d)^{\otimes 3n}$ and an invariant $\langle\psi|^{\otimes3}W|\psi\rangle^{\otimes3}$. We write $\mathcal L(W)$ for the real part of this invariant averaged over all assignments of the same letters to the parties. The average is defined for any state and depends only on the six letter multiplicities. Multiplying $W$ on the left or right by the same permutation at every party leaves its expectation invariant, since that permutation fixes $\psi^{\otimes3}$. Inverting all letters conjugates the expectation. Together these operations permute the multiplicities within the even and odd triples independently and also exchange the triples.\footnote{The left and right actions give $36$ distinct transformations since $S_3$ has trivial center. Inversion is outside this subgroup since it fixes $e$ and is not a conjugation. The resulting group has order $72$, the number of transformations preserving or exchanging the parity triples.}

\begin{lemma}[known invariants]\label{lem:fixed}
Relabel by the symmetries above so that the most frequent even letter is $e$ and the most frequent odd letter is $s$. Let $z$ and $w$ be their counts, and let $k=n-z-w$. If $k\le\lfloor n/2\rfloor$, then for an AME state
\[
 \mathcal L(W)=d^{-k-\min(h,\,n-h)},
\]
where $h$ counts the letters $r,r^2,s$ after this relabelling.
\end{lemma}

\begin{proof}
The letters $e$ and $s$ leave copy three untouched. Copy three is therefore acted on only by the $k$ parties carrying the other four letters. Its reduced state on those $k$ parties is $\id/d^k$. Tracing out copy three on these parties removes copy three from each permutation. Each of these $k$ traces contributes $1/d$. The local action on copies one and two is
\[
\begin{array}{c|cc}
\text{original letter} & e,\ rs,\ r^2s & s,\ r,\ r^2\\
\text{action after deleting copy three} & \text{identity} & \text{swap}
\end{array}
\]
The remaining $h$ swaps give the purity~\eqref{eq:purity}.
\end{proof}

At $n=15$ Lemma~\ref{lem:fixed} fixes $377$ of the $448$ invariants. The remaining $71$ are variables in the tests below.

\subsection{Two families of three-copy tests}
The ordinary tests use the three irreducible representations of the permutations of three copies. At each party, the trivial and sign representations give positive operators. The two-dimensional representation gives a positive operator with an auxiliary qubit. Contracting the auxiliary qubits of two parties with a singlet gives a positive operator on those parties.

The transposed tests use the same product and contraction construction with different local operators. These operators become positive after transposing copy three at every party. Moving the transpose from the operator to the state in the trace replaces the third copy by its complex conjugate. The resulting product state is positive, so each contraction again has a nonnegative expectation.

In both families, let $Q(v)$ be a product of the local operators contracted against an auxiliary vector $v$. Each test requires
\[
  \mathcal L(Q(v))\ge0\quad\text{for every }v\text{ in the chosen space}.
\]
The left side is a quadratic form in $v$. It is nonnegative throughout the chosen space if and only if its matrix is positive semidefinite. Appendix~\ref{app:families} defines the local operators and the spaces. For fifteen qutrits, one rational assignment of the unknown expectations makes all $295$ ordinary matrices positive semidefinite. A different assignment does the same for all $408$ transposed matrices~\cite{Supplement}.

\subsection{The certificate}
\label{sec:certificate}
We combine twelve ordinary tests with positive weights to obtain $\mathcal L(O)\ge0$, and four transposed tests to obtain $\mathcal L(T)\ge0$. The polynomials $O$ and $T$ are given in Appendix~\ref{app:certificate}. Each contains the same $34$ unknown expectations, with opposite coefficients. Let $J$ be their total contribution to $3^{15}\mathcal L(O)$. The ordinary inequality then requires $J\ge162\,437\,100\,831\,360$, while the transposed inequality requires $J\le162\,421\,843\,199\,616$. The lower bound exceeds the upper bound by $15\,257\,631\,744$. Adding the two inequalities eliminates $J$. Inserting the known values from Lemma~\ref{lem:fixed} gives
\[
 \mathcal L(O+T)=-\frac{775\,168}{729}<0 .
\]
This contradicts positivity and proves Theorem~\ref{thm:main}. The supplement verifies the cancellation and the negative total in exact integer arithmetic, both from the factored polynomials and from the sixteen contractions~\cite{Supplement}.

\begin{figure}[htbp]
\centering
\includegraphics[width=\linewidth]{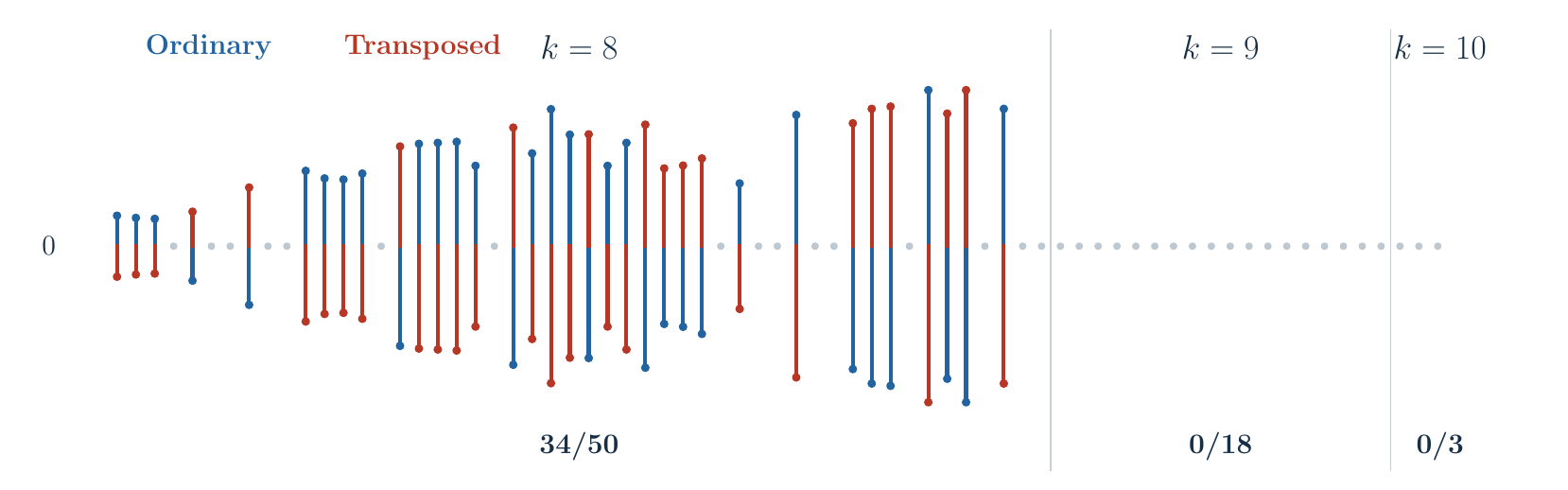}
\caption{Cancellation in the fifteen-qutrit certificate. Each column is one of the $71$ unknown expectations, grouped by $k$, the number of parties that move copy three after the relabelling of Lemma~\ref{lem:fixed}. The coefficients in $O$ and $T$ are equal in magnitude and opposite in sign. Bar heights are the signed fourth roots of the coefficients on a common scale. Grey dots mark zero coefficients. For each $k$ the numerator counts nonzero coefficients in $O$ and the denominator counts all unknown expectations.}
\label{fig:coefficients}
\end{figure}

All $34$ unknown expectations in $J$ have $k=8$, just beyond the range $k\le7$ covered by Lemma~\ref{lem:fixed}. Neither polynomial uses any of the $21$ unknown expectations with $k=9$ or $10$ (Fig.~\ref{fig:coefficients}).

\section{Equality in Scott's bounds}
\label{sec:scott}

At equality in Scott's bounds, the correlation weight vanishes on every set of $\lfloor n/2\rfloor+2$ parties. The absence of that correlation gives an identity between reduced states. Inserting the identity in one of three copies yields recurrences for the permutation expectations. For odd $n$ the recurrences force a family of commuting projectors whose joint eigenspaces cannot have the required dimensions, except at $d=3$, where a shadow inequality excludes equality instead. For even $n$ and $d>2$ the recurrences contradict their own boundary values.

\begin{theorem}\label{thm:scott}
If $\AME(n,d)$ exists, then
\[
 n\le 2d(d+1)-3\ \ \text{for odd }n,\qquad
 n\le 2d^2-4\ \ \text{for even }n\text{ and }d>2.
\]
For $d=2$ the even bound $n\le6$ is attained by $\AME(6,2)$~\cite{HuberTable}.
\end{theorem}

The excluded endpoints for small $d$ are
\begin{center}
\begin{tabular}{@{}crrrrr@{}}
\toprule
$d$ & 2 & 3 & 4 & 5 & 6\\
\midrule
odd endpoint excluded & 11 & 23 & 39 & 59 & 83\\
even endpoint excluded & -- & 16 & 30 & 48 & 70\\
\bottomrule
\end{tabular}
\end{center}
The shadow inequalities already exclude $(11,2)$, $(23,3)$, $(16,3)$, $(30,4)$, $(39,4)$, and $(48,5)$. The three endpoints $(59,5)$, $(70,6)$, and $(83,6)$ pass the shadow inequalities but violate Theorem~\ref{thm:scott}~\cite{Supplement}. The proof is in Appendix~\ref{app:scott}.

Figure~\ref{fig:landscape} shows where the two theorems add exclusions to Scott's original bounds and the shadow inequalities.

\begin{figure}[htbp]
\centering
\includegraphics[width=\linewidth]{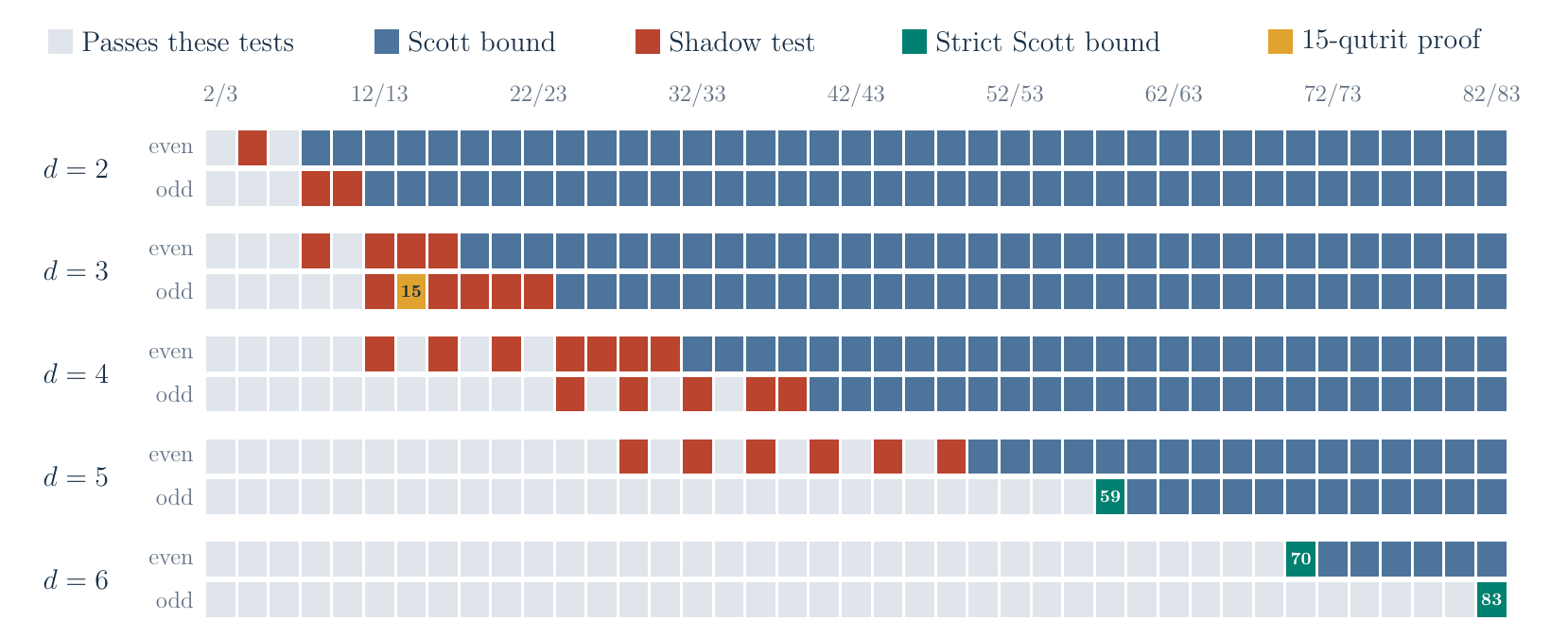}
\caption{Exclusions for $2\le d\le6$ and $2\le n\le83$. Each column pairs an even length $n$ (upper row) with $n+1$ (lower row). A coloured cell records the first test, in legend order, that excludes that case. The numbered cells show the additional exclusions from Theorem~\ref{thm:main} ($n=15$) and Theorem~\ref{thm:scott} ($n=59,70,83$). Grey cells pass all tests shown and include both known examples and unresolved cases.}
\label{fig:landscape}
\end{figure}

\section{Discussion and extensions}
\label{sec:outlook}

The only remaining open case for qutrits is $n=11$~\cite{HuberTable}. Any example would have to be a non-stabilizer state~\cite{Danielsen}. Lemma~\ref{lem:fixed} leaves $24$ unknown expectations, and one rational assignment passes both matrix families~\cite{Supplement}. Four copies could provide additional constraints. For example, the Schmidt decomposition across a five-versus-six cut makes each six-party reduction proportional to a rank-$3^5$ projector. Products of such projectors on overlapping groups could constrain their compatibility.

The two families can also be evaluated at larger local dimension. For $d=4$, Scott's bounds and the shadow inequalities leave $22$ lengths. Each admits a rational assignment that passes both matrix families of Appendix~\ref{app:families}, for a total of $29\,606$ matrices~\cite{Supplement}. At $n=15$, the $703$ matrices have the same indices as for qutrits, but their entries use $d=4$. Thus the combined tests give no further exclusions for $d=4$.

For any number of copies, one can combine local permutations and transpose any subset of the complete copies before testing positivity. Taking the identity on an additional copy recovers every earlier inequality. For comparison, Yu et al.~\cite{YuMarginal} give a complete symmetric-extension hierarchy for the pure-state marginal problem.

For fifteen qutrits, Theorem~\ref{thm:main} gives a lower bound of two on the rank of a state with the prescribed marginals. We do not know whether rank two is attainable. The proof uses equality of the purities on complementary sets, which follows from the Schmidt decomposition of a pure state. A test at fixed mixed-state rank would need new constraints in place of that equality.

For approximate AME states, MathWorkbench / felayerlatos~\cite{MathWorkbench} give a positive lower bound on $\max_{|S|=7}\norm{\rho_S-\id/3^7}_1$ for pure states of fifteen qutrits.

\section*{Use of AI tools}
The author used OpenAI Codex and Anthropic Claude to help develop and check the proofs, write and test the verification code, and draft and revise the manuscript. The author takes full responsibility for the results and the text.

\section*{Data availability}
The supplementary archive contains the certificate, rational assignments, and exact verification programs~\cite{Supplement}. The two certificate checks require only Python~3.

\appendix

\section{Positivity of the two families}
\label{app:families}

\paragraph{Ordinary family.}
At one party define
\[
 X=\sum_g g,\qquad Y=\sum_g \operatorname{sgn}(g)\,g,\qquad
 M=\sum_g \pi(g)\otimes g,
\]
where $g$ runs over $S_3$. The auxiliary representation has $\pi(r)=\mathrm{diag}(\omega,\bar\omega)$ with $\omega=e^{2\pi i/3}$, and $\pi(s)=\sigma_x$ exchanges the two auxiliary components. The sum of a unitary representation over $S_3$ is six times an orthogonal projector. The sum is Hermitian because inversion permutes the group elements, and its square is six times the sum because each element occurs in six products. Applied to the permutation, signed permutation, and $\pi\otimes(\text{permutation})$ representations, this gives $X,Y,M\succeq0$.

Write the entries of $M$ as $A,B,C,D$. In the site-averaged polynomial notation, $\Delta=AD-BC$ represents the contraction of $M\otimes M$ with $(|01\rangle-|10\rangle)/\sqrt2$. This gives the symmetrized two-party operator
\[
 \tfrac12(A\otimes D+D\otimes A-B\otimes C-C\otimes B)\succeq0 .
\]
Products on distinct parties and auxiliary contractions preserve positivity, giving
\begin{equation}
 \mathcal L\bigl(X^aY^b\Delta^c\,v^*M^{\otimes m}v\bigr)\ge0,\qquad a+b+2c+m=n.
 \label{eq:positive}
\end{equation}
For the real vectors used here, conjugating the coefficients sends $M$ to $\sigma_x M\sigma_x$ and preserves the quadratic form because $\sigma_x^{\otimes m}v=\pm v$. Thus the tested polynomials have real coefficients. For such polynomials, $\mathcal L$ is the expectation in $(\rho^{\otimes3}+\bar\rho^{\otimes3})/2$, averaged over party assignments.

\paragraph{Transposed family.}
The rows below give the coefficient lists of $X'$, $Y'$, $A'$, $B'$, $C'$, and $D'$ before transposition. The column order is $e,r,r^2,s,rs,r^2s$.
\[
\begin{pmatrix}
d+1&-1&-1&d+1&-1&-1\\d-1&1&1&1-d&-1&-1\\
0&1&1&0&1&1\\0&-1&1&0&1&-1\\
0&1&-1&0&1&-1\\0&-1&-1&0&1&1
\end{pmatrix}.
\]
Transposing copy three on every party preserves the trace pairing, and the state becomes $(\rho\otimes\rho\otimes\bar\rho+\bar\rho\otimes\bar\rho\otimes\rho)/2\succeq0$. Put $V|a\rangle=\sum_b|abb\rangle$, $W=sV$ and $V_\pm=V\pm W$. Transposition fixes $e$ and $s$ and sends $(r,r^2,rs,r^2s)$ to $(WV^*,VW^*,WW^*,VV^*)$. The operator matrix after transposition is the Gram matrix
\[
 M'=\begin{pmatrix} V_+\\-V_-\end{pmatrix}
     \begin{pmatrix} V_+^*&-V_-^*\end{pmatrix}\succeq0 .
\]
The scalars are $X'=(d+1)(\id+s)-V_+V_+^*$ and $Y'=(d-1)(\id-s)-V_-V_-^*$. Since $sV_\pm=\pm V_\pm$, the range of $V_\pm$ lies in the corresponding eigenspace of $s$, and $V_\pm^*V_\pm=2(d\pm1)\id$. Hence $X'$ and $Y'$ are $2(d\pm1)$ times the projectors onto the complement of that range within the eigenspace. The same determinant and auxiliary contractions give Eq.~\eqref{eq:positive} with the primed letters.

\paragraph{Matrix tests used in the comparisons.}
Let $u_j$ be the sum of the auxiliary basis vectors whose $m$ bits contain exactly $j$ ones. For each $(a,b,c,m)$ the ordinary tests use Eq.~\eqref{eq:positive} on the real span of $u_j+(-1)^{b+c}u_{m-j}$ with $0\le j\le m/2$ and $m-2j$ divisible by three. We omit a zero vector and count the middle weight only once. The transposed tests use the span of $u_j$ with $0\le j\le m$ and $j\equiv b+c\bmod 2$. For a basis $(v_j)$ of either space, the matrix entries are $\mathcal L(X^aY^b\Delta^c\,v_j^*M^{\otimes m}v_k)$, using primed forms in the transposed family.

\section{The certificate}
\label{app:certificate}

Take $n=15$ and $d=3$. Products always refer to distinct parties, and polynomials are evaluated with $\mathcal L$.

\paragraph{Auxiliary vectors.}
With $u_j$ as in Appendix~\ref{app:families}, for $m=0,2,4$ the contraction of $M^{\otimes m}$ with $u_{m/2}$ is $1,2,6$ times the polynomial $U_m$ below. For $m=3,6$ the vectors $u_0\pm u_m$ give $A^m+D^m\pm(B^m+C^m)$ which equal $p\pm q$ at $m=3$ and $L\pm H$ at $m=6$. For $m=5,8$ the vector $u_1-u_{m-1}$ gives
\[
 m\left[(A^{m-2}+D^{m-2})(a+(m-1)b)-(B^{m-2}+C^{m-2})(b+(m-1)a)\right],
\]
by separating the positions where the exceptional bit is equal or unequal.

\paragraph{Ordinary polynomial.}
For a triple of letters let $f_1,f_2,f_3$ be its elementary symmetric polynomials of degrees $1,2,3$, and put
\[
 a=f_1^2-3f_2,\qquad p=2f_1^3-9f_1f_2+27f_3,\qquad L=p^2-2a^3 .
\]
Write $(a,p,L)$ for the even triple $(e,r,r^2)$ and $(b,q,H)$ for the odd triple. In the ordinary family $a=AD$, $b=BC$, $p=A^3+D^3$, $q=B^3+C^3$, $L=A^6+D^6$, $H=B^6+C^6$ and $\Delta=a-b$. With
\[
\begin{array}{c|l|r|r}
 m&U_m&\alpha_m&\beta_m\\\hline
 0&1&46320&1022336\\
 2&a+b&556192&14728896\\
 4&a^2+4ab+b^2&4132128&62462400\\
 5&p(a+4b)-q(b+4a)&6506500&76636560
\end{array}
\]
the ordinary polynomial is
\begin{align*}
 O=Y^7\Big[&
 \sum_{m\in\{0,2,4,5\}} Y^{6-m}(\alpha_m XY+\beta_m\Delta)U_m
 +Y^3\big(755664\,Y^2(p+q)+26970944\,\Delta(p-q)\big)\\
 &+25309284\,Y^2(L-H)+40401504\big(L(a+7b)-H(b+7a)\big)\Big].
\end{align*}
Every summand is a positive multiple of a test of the form~\eqref{eq:positive}, so $\mathcal L(O)\ge0$.

\paragraph{Transposed polynomial.}
With the transposed operators,
\[
 T=243\,A'^{10}\big[49868\,Y'^3(A'D'+11B'C')+36361\,Y'A'^2\Delta'+5509\,Y'^2A'^3+2010\,X'A'^4\big].
\]
For $m=12$ the vector $u_1$ gives $12A'^{10}(A'D'+11B'C')$, and the other terms use $u_0$. Hence $\mathcal L(T)\ge0$.

\paragraph{Evaluation.}
Expand $O$ and $T$ as polynomials in the six letters and collect monomials by the two sorted triples of counts. For each invariant $\eta$, let $c_P(\eta)$ be the sum of the coefficients of its monomials in $P$. Lemma~\ref{lem:fixed} gives
\[
 3^{15}\mathcal L(P)=C_P+\sum_{\eta\ \text{unknown}}c_P(\eta)F_\eta,\qquad F_\eta=3^{15}\mathcal L(W_\eta).
\]
The constants and free coefficients are
\[
 C_O=-162\,437\,100\,831\,360,\qquad
 C_T=162\,421\,843\,199\,616,\qquad
 c_T(\eta)=-c_O(\eta).
\]
There are $34$ nonzero free coefficients in $O$. The supplement checks the expansion by two independent calculations.

\section{Proof of the strict Scott bounds}
\label{app:scott}

\subsection{The vanishing correlation term}
Write $d^{|S|}\rho_S=\sum_{T\subseteq S}Q_T\otimes \id_{S\setminus T}$, where each $Q_T$ is traceless on each party of $T$ and $Q_\varnothing=1$. Then $a(T)=d^{-|T|}\Tr(Q_T^2)$. Put $n=2m+\epsilon$ with $\epsilon\in\{0,1\}$. All weights on one through $m$ parties vanish. At size $m+1$ they equal $d^{2-\epsilon}-1$, so at size $m+2$ they are
\[
 d^{4-\epsilon}-1-(m+2)(d^{2-\epsilon}-1).
\]
Nonnegativity gives Scott's bounds. At either endpoint $Q_S=0$ on every $(m+2)$-set. Summing the embedded $(m+1)$-party reductions counts the identity $m+2$ times and each remaining component once. Therefore
\begin{equation}
 \rho_S=\sum_{t\in S}\frac{\id_t}{d}\otimes\rho_{S\setminus\{t\}}
 -(m+1)\frac{\id_S}{d^{m+2}}. \label{eq:missing}
\end{equation}

Write $F(z,x,y;w,u,v)$ for $d^n$ times the invariant $\mathcal L$ with $z,x,y$ parties carrying $e,r,r^2$ and $w,u,v$ carrying $s,rs,r^2s$. The two triples can be permuted independently or exchanged.

\subsection{Deleting a copy}
With $h=w+x+y$, Lemma~\ref{lem:fixed} reads
\begin{equation}
 F(z,x,y;w,u,v)=d^{z+w-\min(h,n-h)}\quad\text{if } z+w\ge n-m. \label{eq:known}
\end{equation}
This applies whenever some relabelling meets the threshold, with $h$ computed after relabelling. All relabellings that meet it give the same value.

\subsection{Using the missing weight}
Now take $z+w=n-m-2$, so that copy three is moved on $m+2$ parties. Inserting~\eqref{eq:missing} on copy three replaces each moved letter in turn by its two-copy action. Let $F_{x\to w}$ denote the invariant with $x$ decreased and $w$ increased by one. Terms with zero prefactor are omitted. The last term of~\eqref{eq:missing} leaves $h$ swaps. After multiplying by $d$,
\begin{equation}
 dF=xF_{x\to w}+yF_{y\to w}+uF_{u\to z}+vF_{v\to z}-(m+1)d^{n-m-1-\min(h,n-h)}.
 \label{eq:rec}
\end{equation}
The coefficient of each replacement counts the possible parties. For each replacement type every new assignment has the same number of preimages, so averaging gives the uniform average at the new counts. No symmetry of the state under exchange of parties is needed.

\subsection{Odd length}
Here $m=d^2+d-1$. Define $A_i=F(0,i,i;1,m-i,m-i)$ for $0\le i\le m$. Equation~\eqref{eq:known} gives $A_m=d$. For $0\le i<m$ apply~\eqref{eq:rec} to $(i,0,i+1;m-1-i,1,m-i)$. Here $h=m$. Both the original invariant and the $u\to z$ replacement equal $d$ by~\eqref{eq:known} after rearranging each triple. The other two nonzero terms give $A_i$ and $A_{i+1}$, and
\begin{equation}
 (i+1)A_i+(m-i)A_{i+1}=2d^2 .
\end{equation}
With $c=2d/(d+1)$ the unique solution is $A_i=c-(d-c)(-1)^i/\binom mi$, as follows by substitution and oddness of $m$. In particular
\begin{equation}
 F(1,m,m;0,0,0)=A_0=\frac{d(3-d)}{d+1}.\label{eq:A}
\end{equation}

\paragraph{Equality in a sum of squares.}
Fix an ordered partition of the parties into groups of sizes $1,m,m$. Let $D=d^m$ and write
\[
 |\psi\rangle=(dD)^{-1/2}\sum_{a=1}^d |a\rangle\otimes\operatorname{vec}(K_a),
\]
where the $D\times D$ matrices use the two large groups as row and column indices. Maximal mixing on these groups gives $\sum_aK_aK_a^*=\sum_aK_a^*K_a=d\,\id_D$. Let $f$ be $d^n$ times the real part of the three-copy expectation for this fixed partition, with $e,r,r^2$ on the three groups, so that $F(1,m,m;0,0,0)$ is the average of $f$ over partitions. Define $T_{abc}=K_aK_b^*K_c$ and $S_{abc}=(T_{abc}+T_{cba})/2$. Contracting row indices cyclically and column indices in reverse gives
\[
 d^2D f=\operatorname{Re}\sum_{abc}\Tr(T_{abc}T_{cba}^*).
\]
We use the Frobenius inner product summed over $a,b,c$, so $\norm{T}^2=\sum_{abc}\Tr(T_{abc}^*T_{abc})$. The two maximal-mixing identities give $\norm{T}^2=d^3D$, hence $\norm{S}^2=(d^3D+d^2Df)/2$. For $H_{abc}=\delta_{ab}K_c+\delta_{bc}K_a$ we have $\sum_a S_{aac}=dK_c$, so $\langle S,H\rangle=2d^2D$ and $\norm{H}^2=2d(d+1)D$. Thus
\[
 \norm{S-\tfrac{d}{d+1}H}^2=\frac{d^2D}{2}\left(f-\frac{d(3-d)}{d+1}\right).
\]
By~\eqref{eq:A} the right side averages to zero over partitions, so the square vanishes on every partition.

\paragraph{Dimension count.}
Set $V_a=\sqrt{(d+1)/(2d)}\,K_a$. The equality reads
\begin{equation}
 V_aV_b^*V_c+V_cV_b^*V_a=\delta_{ab}V_c+\delta_{bc}V_a.\label{eq:triple}
\end{equation}
Taking $a=b=c$ makes $V_a$ a partial isometry with initial and final projectors $P_a=V_a^*V_a$ and $Q_a=V_aV_a^*$. Both families sum to $k\,\id_D$ with $k=(d+1)/2$. For $i\ne j$,~\eqref{eq:triple} gives $Q_iV_j=V_j(\id-P_i)$. Multiplying on the left by $V_j^*$ makes $P_j(\id-P_i)$ Hermitian, so the $P_i$ commute. Multiplying on the right by $V_j^*$ shows likewise that the $Q_i$ commute. Each common eigenvector has exactly $k$ indices with eigenvalue one. For even $d$, including $d=2$, this is impossible because $k$ is not an integer.

\paragraph{Odd local dimension.}
Suppose $d$ is odd. Label the joint eigenspaces of the $P_i$ by $k$-subsets $U$ and those of the $Q_i$ by $k$-subsets $U'$, allowing zero spaces. For $j\in U$, $V_j$ maps the $U$ space isometrically onto the space labelled by $U'=U^c\cup\{j\}$. Surjectivity follows from the adjoint relations and $V_jV_j^*=Q_j$. For any $i\notin U$, applying $V_i^*$ to this space reaches the space labelled by $(U\setminus\{j\})\cup\{i\}$. These exchanges connect all $k$-subsets, so all input spaces have equal dimension and $\binom dk$ divides $d^m$. Write $d=2t+1$, so $\binom dk=d\binom{2t}t/(t+1)$. For even $t\ge2$ this integer is even, since $\binom{2t}t=2\binom{2t-1}{t-1}$ and $t+1$ is odd. For odd $t\ge3$, Bertrand's postulate gives a prime $t<p<2t$. It divides $\binom{2t}t$, exceeds $t+1$, and does not divide $d$ because $p<d<2p$. Both cases contradict divisibility. For $d=3$, so $n=23$, the shadow inequality with twenty antisymmetric and three symmetric local projectors gives
\[
 2^{23}3^{11}p=\sum_{a=0}^3\sum_{b=0}^{20}(-1)^b\binom3a\binom{20}b\,3^{11-\min(a+b,\,23-a-b)}=-2224<0 .
\]
This completes the odd case.

\subsection{Even length}
Here $m=d^2-1$ and $L=m-1$. Define $C_i=F(1,i,i;1,L-i,L-i)$. Equation~\eqref{eq:known} gives $C_0=C_L=d$. Set $j=L-1-i$ for $0\le i<L$. Apply~\eqref{eq:rec} to $(i,1,i+1;j,1,j+1)$. Its value is $1$ by~\eqref{eq:known}, its $h$ is $m$, and the replacement invariants in order are $d,C_i,d,C_{i+1}$. Since $(m+1)/d=d$,
\[
 (i+1)C_i+(L-i)C_{i+1}=0,\qquad C_i=d\,u_i,\qquad u_i=\frac{(-1)^i}{\binom Li}.
\]
For odd $d$, $L$ is odd and $C_L=-d$, a contradiction.

\paragraph{Even local dimension.}
Assume $d\ge4$ even, so $L$ is even. Define
\[
\begin{aligned}
 E_i&=F(0,i,i;2,L-i,L-i) &&(0\le i\le L),\\
 B_i&=F(1,i,i+1;2,j,j),\qquad D_i=F(2,i,i+1;1,j,j) &&(0\le i<L).
\end{aligned}
\]
Equation~\eqref{eq:known} gives $E_L=B_{L-1}=d^2$ and $D_{L-1}=d$. The substitutions in~\eqref{eq:rec} are
\begin{center}
\small
\begin{tabular}{@{}lcccccc@{}}
\toprule
Word & $F$ & $h$ & $x\to w$ & $y\to w$ & $u\to z$ & $v\to z$\\
\midrule
$(i,0,i+1;j,2,j+1)$ & $d$ & $m-1$ & --- & $E_i$ & $1$ & $E_{i+1}$\\
$(i,1,i+1;j,2,j)$ & $B_i$ & $m$ & $d$ & $D_j$ & $C_{i+1}$ & $D_{j-1}$\\
$(i,2,i+1;j,1,j)$ & $D_i$ & $m+1$ & $1$ & $B_j$ & $E_j$ & $B_{j-1}$\\
\bottomrule
\end{tabular}
\end{center}
and they give
\[
\begin{aligned}
 (i+1)E_i+(L-i)E_{i+1}&=2m,\\
 dB_i&=(i+1)D_j+jD_{j-1}+2C_{i+1},\\
 dD_i&=(i+1)B_j+jB_{j-1}+E_j+2-d^2.
\end{aligned}
\]
Thus $E_i=2+Lu_i$ by the endpoint value. For vectors indexed from $0$ to $L-1$ put $(Tf)_j=(L-j)f_j+jf_{j-1}$ and $(Rf)_j=f_{L-1-j}$. Since $C_{i+1}=C_j$ by exchanging the two triples, the other rows give $TD-dRB=-2C$ and $TB-dRD=L-E$. Subtracting,
\begin{equation}
 (T+dR)(B-D)=L-2+(2d-L)u,\label{eq:diff}
\end{equation}
where a scalar denotes a constant vector and $C,E,u$ are restricted to the first $L$ indices.

Identify a vector with its interpolating polynomial of degree below $L$. Writing $Tf(j)=Lf(j)+j(f(j-1)-f(j))$ shows that $T$ maps a monomial of degree $k$ to a polynomial of degree $k$ with leading coefficient $L-k$. Reflection multiplies that coefficient by $(-1)^k$. Therefore $RT$ is triangular with diagonal $(-1)^k(L-k)$. A diagonal entry can equal $-d$ only at $k=L-d$ with $k$ odd, but $L-d$ is even. Hence $R(T+dR)=RT+d\,\id$ is invertible. For $v_j=u_{j+1}$ the binomial recurrence gives $Tv=-u$, and evenness of $L$ gives $Rv=u$. The unique solution of~\eqref{eq:diff} is
\[
 B_j-D_j=\frac{L-2}{L+d}+\frac{2d-L}{d-1}u_{j+1}.
\]
At $j=L-1$ this gives $d(3-d)/(d-1)$, while the known endpoint difference is $d^2-d$. They differ by $d(d-2)(d+1)/(d-1)$, which is nonzero for $d>2$. This proves Theorem~\ref{thm:scott}. \hfill$\square$

\end{document}